\documentclass[amsmath,trackchanges]{astronomycomm}

\usepackage{xcolor}

\begin{document}

\title{Mass determination and formation of the PSR J0435+3233 triple system}

\author[orcid=0000-0002-3231-1167,gname=Wang,sname=Bo]{Bo Wang}
\affiliation{International Centre of Supernovae (ICESUN), Yunnan Key Laboratory of Supernova Research, Yunnan Observatories, Chinese Academy of Sciences, Kunming 650216, China}
\email[show]{wangbo@ynao.ac.cn}  

\author[orcid=0009-0008-2437-0184]{Yunlang Guo}
\affiliation{International Centre of Supernovae (ICESUN), Yunnan Key Laboratory of Supernova Research, Yunnan Observatories, Chinese Academy of Sciences, Kunming 650216, China}
\email[show]{yunlang@ynao.ac.cn}

\author[orcid=0009-0007-5354-2611]{Luhan Li}
\affiliation{International Centre of Supernovae (ICESUN), Yunnan Key Laboratory of Supernova Research, Yunnan Observatories, Chinese Academy of Sciences, Kunming 650216, China}
\email[show]{liluhan@ynao.ac.cn}

\author[orcid=0000-0002-9274-3092,gname=Jinlin,sname=Han]{Jinlin Han}
\affiliation{National Astronomical Observatories, Chinese Academy of Sciences, Beijing 100101, China}
\email[]{hjl@nao.cas.cn}

\author[orcid=0009-0000-6595-2537]{Mingkuan Yang}
\affiliation{Department of Astronomy, University of Chile, Santiago, Santiago Metropolitan Region 7591245, Chile}
\email[]{myang@das.uchile.cl}

\author[orcid=0000-0003-4489-9794]{Shu Wang}
\affiliation{National Astronomical Observatories, Chinese Academy of Sciences, Beijing 100101, China}
\email[]{shuwang@nao.cas.cn}

\author[orcid=0000-0002-2577-1990]{Jiao Li}
\affiliation{International Centre of Supernovae (ICESUN), Yunnan Key Laboratory of Supernova Research, Yunnan Observatories, Chinese Academy of Sciences, Kunming 650216, China}
\email[]{lijiao@ynao.ac.cn}

\author[orcid=0000-0002-3007-8197]{Dongdong Liu}
\affiliation{International Centre of Supernovae (ICESUN), Yunnan Key Laboratory of Supernova Research, Yunnan Observatories, Chinese Academy of Sciences, Kunming 650216, China}
\email[]{liudongdong@ynao.ac.cn}

\author[orcid=0000-0002-7642-7583]{Shaolan Bi}
\affiliation{Department of Astronomy, Beijing Normal University, Beijing 100101, China}
\email[]{bisl@bnu.edu.cn}

\author[orcid=0000-0002-0643-8295]{Bin Liu}
\affiliation{Institute for Astronomy, School of Physics, Zhejiang University, Hangzhou 310058, China}
\email[]{liubin23@zju.edu.cn}

\author[orcid=0000-0002-2419-6875]{Zhixiang Zhang}
\affiliation{College of Physics and Information Engineering, Quanzhou Normal University, Quanzhou, Fujian 362000, China}
\email[]{zzx@qztc.edu.cn}

\author[orcid=0000-0003-3137-1851]{Weimin Gu}
\affiliation{Department of Astronomy, Xiamen University, Xiamen, Fujian 361005, China}
\email[]{guwm@xmu.edu.cn}

\author[orcid=0000-0001-9204-7778]{Zhanwen Han}
\affiliation{International Centre of Supernovae (ICESUN), Yunnan Key Laboratory of Supernova Research, Yunnan Observatories, Chinese Academy of Sciences, Kunming 650216, China}
\email[]{zhanwenhan@ynao.ac.cn}

\begin{abstract}


Millisecond pulsars (MSPs) in triple systems are particularly rare. The PSR J0435+3233 triple system contains an MSP and a helium white dwarf (WD) in a $\sim8.0$\,d inner orbit, together with a tertiary in an eccentric $\sim73.5$\,yr outer orbit. However, the parameters and formation of this triple system remain highly uncertain. In this article, we performed the fitting of the spectral energy distribution using photometric observations from the Lijiang $2.4$\,m telescope together with publicly available archival photometry, spanning wavelengths from the optical to the mid-infrared. We also fitted absorption-line profiles in the  Lijiang $2.4$\,m spectrum of the system using stellar atmosphere models to constrain the atmospheric parameters. Combining these results with the distance estimate based on Gaia DR3, we obtained the tertiary parameters (e.g., luminosity and temperature).  By comparing the tertiary observed properties with stellar evolutionary tracks, we constrain it to a
late main-sequence star with mass $\sim1.10-1.15\,M_\odot$, supporting the second set of solutions given by \citet{Yang2026}. We propose a possible evolutionary pathway for the formation of PSR J0435+3233, involving common-envelope stripping of a massive primary, neutron star formation, and subsequent accretion-driven recycling. 
We also investigated the evolution of the inner binary and the influence of the kick velocities on the triple system.
Our simulations indicate that the triple system can survive under natal kicks up to $\sim100\,{\rm km\,s^{-1}}$ while reproducing the observed outer orbit. 
The triple system will eventually evolve into a system consisting of a $\sim1.35\,M_\odot$ NS and a $\sim0.31\,M_\odot$ He WD in an inner orbit, together with a $\sim0.56\,M_\odot$ CO WD in a distant outer orbit.

\end{abstract}

 

\section{Introduction} \label{sec:introduction}

Most stars are thought to be formed in binary or multiple star systems 
\citep[see][]{Bonnell2003MNRAS.343..413B}.
It has been suggested that the larger the mass of stars, the higher the likelihood of them forming multiple star systems, with the triple star fraction rising to $\sim20–30$\% or even higher values for the most massive stars \citep[see, e.g.,][]{Tokovinin2006A&A...450..681T,Rappaport2013ApJ...768...33R,Moe2017}.
Triple systems can remain dynamically stable over the long term if they possess a hierarchical structure, such as a close inner binary orbited by a distant tertiary star \citep[see][]{Mardling2001MNRAS.321..398M}. 
According to estimates of \citet{Iben1999ApJ...511..324I},
in approximately 70\% of triple systems, the inner binary is sufficiently close that its primary star will fill its Roche lobe.

Massive stars in triple systems can form neutron stars (NSs) via 
core-collapse supernovae, producing millisecond pulsars (MSPs) through recycling.
MSPs in triple systems can serve as ‌instrumental samples for studying stellar evolution 
and as critical probes for testing gravitational theories.
‌A hierarchical triple containing an MSP preserves information about both 
compact object formation and subsequent mass transfer, as follows: (1) 
The SN explosion changes the mass and velocity of the inner binary, potentially disrupting the outer orbit. (2) Subsequent mass-accretion can spin up the NS, leading to its recycling, while mass loss from the system alters its orbital parameters.

Among the numerous triple systems that have been discovered, those containing MSPs are  exceedingly rare.
The first MSP (PSR J0337+1715) discovered in a triple system was reported by 
\citet{Ransom2014Natur.505..520R}, consisting of an MSP and two white dwarfs (WDs) in two near circular orbits. \citet{Tauris2014} studied 
the formation of PSR J0337+1715, illustrating how envelope stripping, SN survival, and recycling can be connected in a triple \citep[see also][]{Sabach2015MNRAS.450.1716S}. 
The strong equivalence principle with the triple system PSR J0337+1715 has been tested
\citep[see, e.g.,][]{Shao2016PhRvD..93h4023S,Voisin2020A&A...638A..24V,Iorio2024Univ...10..206I}.

Using the Five-hundred-meter Aperture Spherical radio Telescope 
\citep[FAST; see][]{NanRendong2006ScChG..49..129N},
more than 1300 pulsars have been discovered \citep[see, e.g.,][]{Han2021RAA....21..107H, Han+2025RAA....25a4001H}. Among them, there are more than 200 MSPs, a kind of rotation-powered radio pulsars with spin periods that usually occur in $<30$\,ms, and $\sim80\,\%$ of them are in binaries. 
PSR J0435+3233 is an MSP with a spin period of $\sim3.20$\,ms, discovered by \citet{WuQingdong2026NatAs..10.1020W} in the CRAFT survey by \citet{LiDi2018IMMag..19..112L}. After pulsar timing for 5\,yr, \citet{WuQingdong2026NatAs..10.1020W} found that it is in a binary system with a He WD companion in a nearly circular, approximately 8\,d orbit. 
\citet{Yang2026} and \citet{Freire2026arXiv260727462F} independently found the second optical companion for this binary system. 
This is the first MSP triple system that is currently evolving. 

Based on multi-band observational data (i.e., FAST open data, archived optical/infrared and gamma-ray data),
\citet{Yang2026} identified 
PSR J0435+3233 in a hierarchical triple system with a He WD as a close inner binary and a sun-like G-type star as the distant tertiary.
\citet{Yang2026} provided two sets of solutions, i.e., $(M_{\rm NS},M_{\rm WD},M_3)=(1.16\pm0.05,\,0.273\pm0.008,\,0.91\pm0.05)\,M_\odot$ for a mutual inclination near $85^\circ$, and $(1.34\pm0.15,\,0.305\pm0.023,\,1.13\pm0.07)\,M_\odot$ for a solution near $54^\circ$, where $M_{\rm NS}$, $M_{\rm WD}$ and $M_3$ are the masses of the NS, WD and tertiary, respectively\footnote{After proof-reading of the ApJ Letter \citep[see][]{Yang2026}, Prof. J.~L. Han told the co-authors that the second solution with a more massive pulsar should be the merely reasonable one, since this MSP has undergone significant mass accretion to spin up. But it was too late to revise the Letter.}. 
Independently, \citet{Freire2026arXiv260727462F} inferred an approximately $1.2\,M_\odot$ F-type MS tertiary from its distance and colors. 
For more studies on the J0435+3233 triple system, see, e.g., 
\citet{ZhangMengqing2026ApJ..1011L..19Z}, \citet{McGloughlin2026arXiv260718219M} and \citet{Gopakumar2026arXiv261003996G}, etc.

The PSR J0435+3233 triple system offers a rare opportunity to study the evolutionary pathways and dynamic processes of primordial triples.‌ However, 
the parameters and formation of this triple system are not yet well determined.
In this article, we aim to provide observational constraints on the PSR J0435+3233 
triple system and then to study its formation and evolution.
In Section~\ref{sec:tertiary}, we present the optical photometric and spectroscopic 
observations of the PSR J0435+3233 triple system, 
including spectral energy distribution (SED) fitting and spectral line fitting for the mass determination of the tertiary. Section~\ref{sec:formation} describes the formation and evolution of this triple system. A discussion and summary are given in Section~\ref{sec:discussion&summary}.

\section{The observational constraints on the PSR J0435+3233 triple system} \label{sec:tertiary}

\subsection{Optical photometry and SED fitting}

\begin{table*}
\centering
\caption{Photometry used in the SED fit.  
Magnitudes are reported in the native catalogue systems.
The central wavelength $\lambda_{\mathrm{c}}$ follows the AstroARIADNE filter library. 
The lower and upper offsets extend to the half-maximum response on either side and sum to the full width at half maximum (FWHM).
They describe the filter width.}
\label{tab:photometry}
\begin{tabular}{lllc}
\hline\hline
Source & Band & Magnitude (mag) & $\lambda_{\mathrm{c}}$ (\AA) \\
\hline
Lijiang $2.4$\,m & $g$ & $17.5296\pm0.0067$ & $4866_{-606}^{+634}$ \\
Lijiang $2.4$\,m & $r$ & $16.6444\pm0.0048$ & $6215_{-715}^{+685}$ \\
Lijiang $2.4$\,m & $i$ & $16.1901\pm0.0037$ & $7545_{-635}^{+645}$ \\
Lijiang $2.4$\,m & $z$ & $16.0115\pm0.0050$ & $8679_{-489}^{+531}$ \\
Gaia & BP & $17.2978\pm0.0063$ & $5129_{-1739}^{+1464}$ \\
Gaia & G & $16.6539\pm0.0028$ & $6425_{-2405}^{+2130}$ \\
Gaia & RP & $15.8756\pm0.0051$ & $7799_{-1507}^{+1318}$ \\
TESS & $T$ & $15.9447\pm0.0098$ & $7972_{-2052}^{+1948}$ \\
Pan-STARRS & $y$ & $15.9178\pm0.0056$ & $9633_{-433}^{+187}$ \\
2MASS & $J$ & $14.847\pm0.039$ & $12408_{-1088}^{+1052}$ \\
2MASS & $H$ & $14.515\pm0.046$ & $16514_{-1234}^{+1236}$ \\
2MASS & $K_s$ & $14.302\pm0.065$ & $21656_{-1376}^{+1334}$ \\
WISE & $W1$ & $14.256\pm0.059$ & $33792_{-3892}^{+4008}$ \\
WISE & $W2$ & $14.277\pm0.070$ & $46293_{-5393}^{+5607}$ \\
\hline
\end{tabular}
\end{table*}

We analysed the optical counterpart identified by \citet{Yang2026} and \citet{Freire2026arXiv260727462F} to constrain the atmospheric and fundamental properties of the tertiary. 
We obtained additional $g$, $r$, $i$, and $z$ photometry of the target with the Lijiang 2.4\,m telescope  equipped with the Yunnan Faint Object Spectrograph and Camera (YFOSC; see 
\citeauthor{2015RAA....15..918F}~\citeyear{2015RAA....15..918F},\citeauthor{2019RAA....19..149W}~\citeyear{2019RAA....19..149W}).
The bias-subtracted and flat-fielded images were astrometrically calibrated using \textsc{Astrometry.net} \citep[see][]{2010AJ....139.1782L}.
We then performed point-spread-function (PSF) photometry of the target using \textsc{AutoPhOT} \citep[see][]{Brennan2022AUTOPHOT}.

We present the Lijiang $2.4$\,m measurements together with the archival photometry used in the SED fit in Table~\ref{tab:photometry}. 
The archival data comprise Gaia DR3 BP, $G$, and RP, TESS, Pan-STARRS1  $y$, 2MASS $JHK_s$, and WISE $W1$ and $W2$. 
We fitted the broadband SED with AstroARIADNE \citep[see][]{Vines2022ARIADNE} using the PHOENIXv2 atmosphere model grid \citep[see][]{Husser2013A&A...553A...6H}. 
The model parameters were the effective temperature ($T_{\rm eff}$), surface gravity ($\log g$), metallicity ([Fe/H]), extinction ($E(B-V)$), and a flux-scale parameter related to the stellar radius and distance. 
We based the prior on line-of-sight reddening on the 3D dust map of \citet{2025ApJS..280...15W}, queried through the China-VO 3D Dust
Extinction Calculator\footnote{\url{https://nadc.china-vo.org/data/dustmaps/calculator}}.
At the adopted distance, the calculator gives $E(B-V)=0.49\pm0.10$ mag. 
We broadened the prior uncertainty to $0.15$ mag to account for the uncertainty in the distance, corresponding to $A_V=1.52\pm0.47$ mag for $R_V=3.1$ \citep{Fitzpatrick1999PASP}.
We adopted a uniform prior of $3.8<\log g<5.0$ and a Gaussian near-solar metallicity prior of $[\mathrm{Fe/H}]=0.0\pm0.2$ dex.

\begin{figure}
\centering
\includegraphics[width=0.60\linewidth]{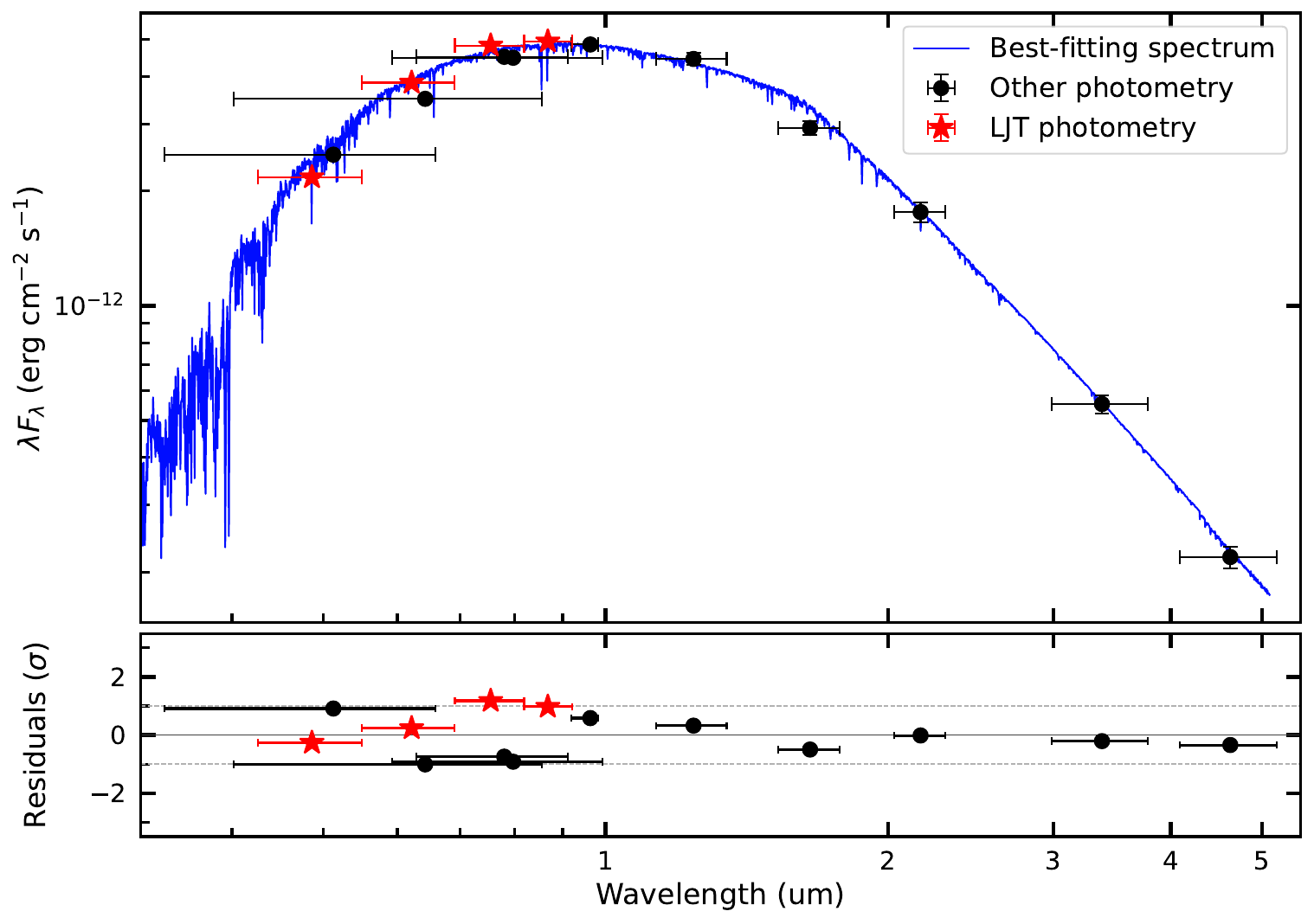}
\caption{
Broadband SED of the optical counterpart to the tertiary in the PSR J0435+3233 triple system. 
The upper panel shows the photometric fluxes used in the AstroARIADNE fit as $\lambda F_\lambda$.
The black stars and circles represent the photometric measurements obtained with the Lijiang 2.4\,m telescope (LJT) and other publicly available archival data, respectively.
Vertical error bars represent the photometric uncertainties, while horizontal bars indicate the full widths at half maximum of the filter response curves.
The blue curve is a representative PHOENIX spectrum at the grid point nearest the posterior median atmospheric parameters, reddened and scaled using the posterior median extinction and angular normalization.
The lower panel shows the residuals relative to the posterior median band-integrated fluxes, divided by the total uncertainties including the fitted additional photometric noise.
The continuous reference spectrum is shown for illustration.}
\label{fig:sed}
\end{figure}

\begin{figure}
\centering
\includegraphics[width=0.5\linewidth]{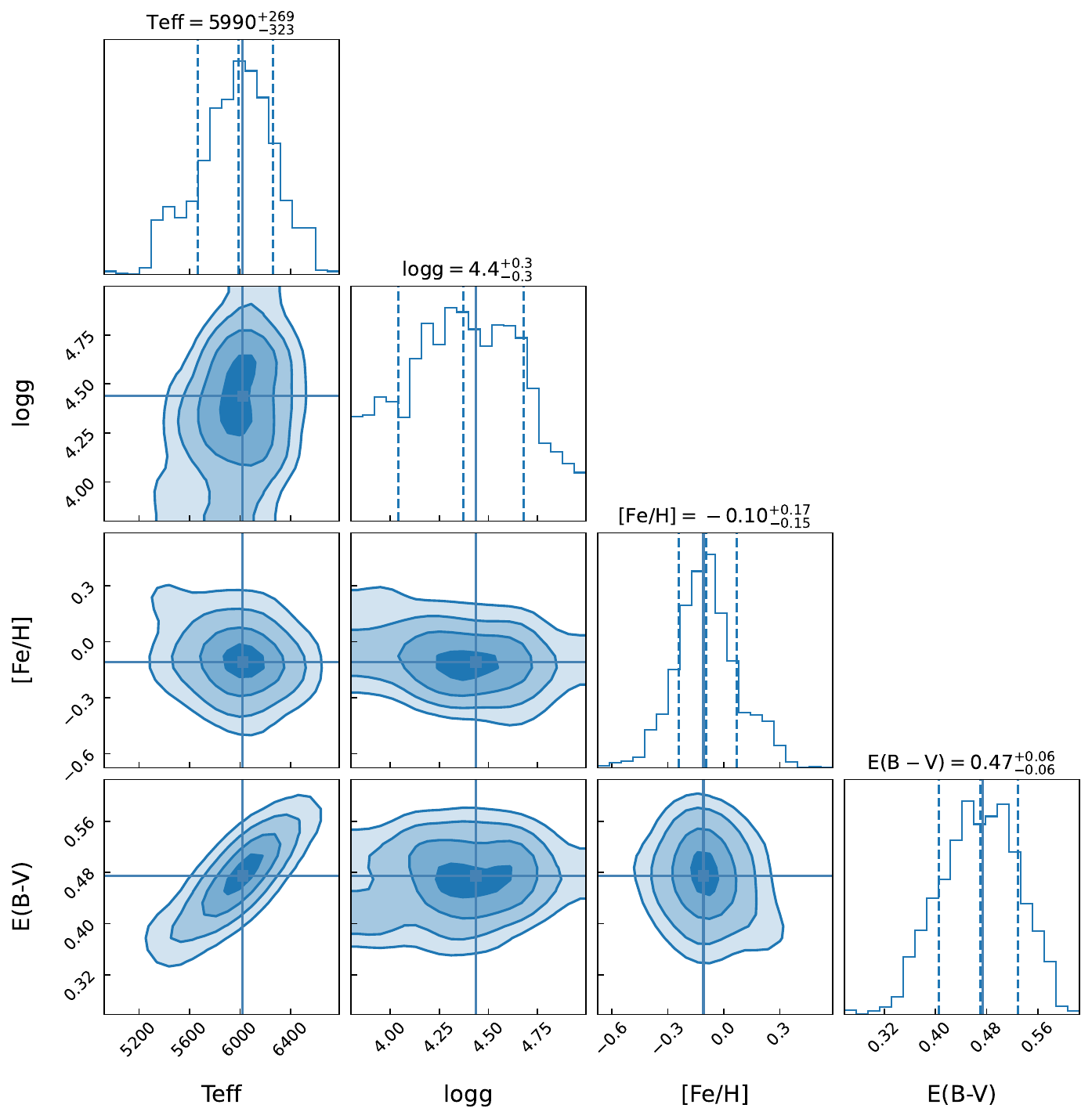}
\caption{
The posterior distributions from the AstroARIADNE SED fit for the effective temperature $T_{\rm eff}$, surface gravity $\log g$, metallicity [Fe/H], and reddening $E(B-V)$.
The dashed vertical lines indicate the 16th, 50th, and 84th percentiles.
}
\label{fig:corner}
\end{figure}

The SED fit and posterior distributions are shown in Figures~\ref{fig:sed} and~\ref{fig:corner}, respectively. 
We obtained $T_{\rm eff} = 5990^{+269}_{-323}\, \mathrm{K}$,
$\log g = 4.4^{+0.3}_{-0.3}$,
$[\mathrm{Fe/H}] = -0.10^{+0.17}_{-0.15}$\,dex,
$E(B-V)  = 0.47^{+0.06}_{-0.06}\ \mathrm{mag}$. 
We note that the SED fitting mainly constrains the effective temperature, reddening, and flux scale, whereas the constraints on $\log g$ and metallicity are weak and correlated with the temperature and extinction. 
We therefore do not interpret the SED-only values of $\log g$ and metallicity as precision spectroscopic measurements.

\subsection{Spectrum observation and line fitting}

\begin{figure}
\centering
\includegraphics[width=0.6\linewidth]{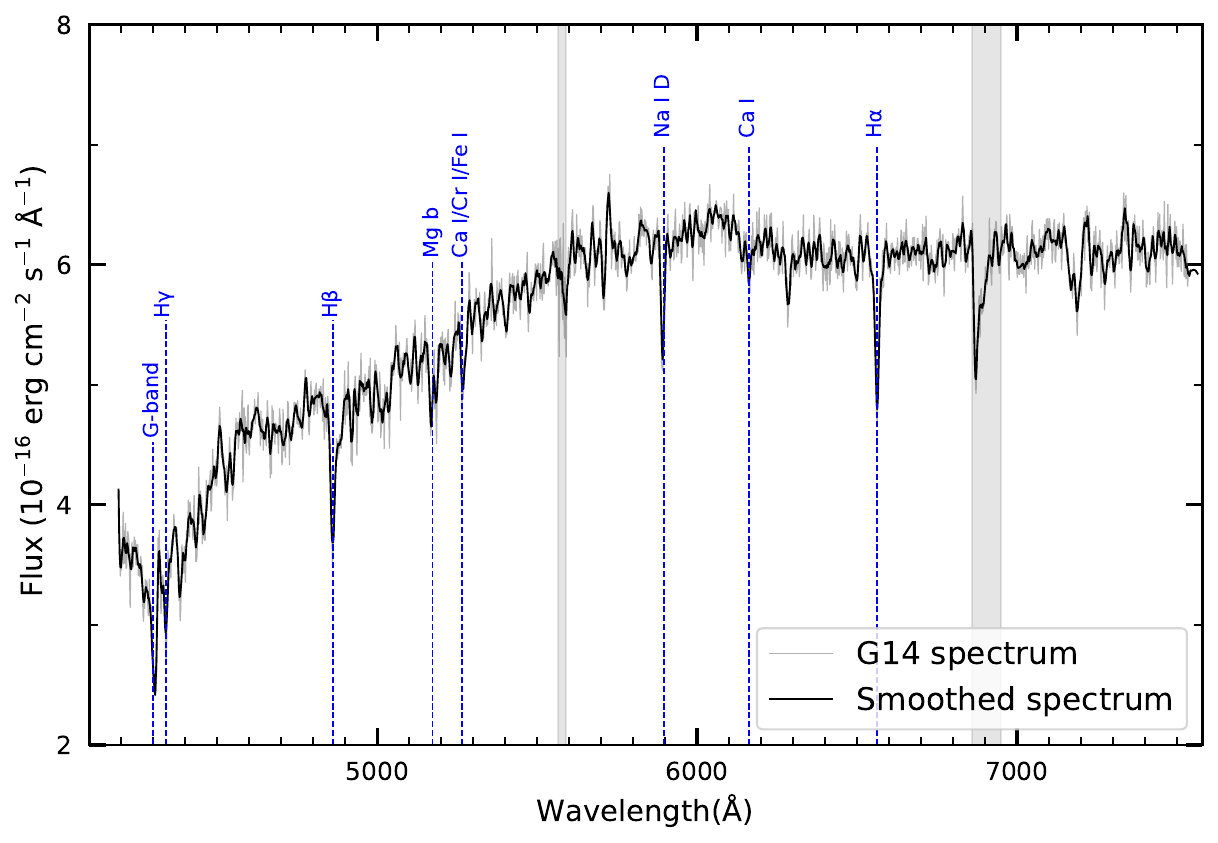}
\caption{
Combined low-resolution spectrum of the optical counterpart to
the tertiary in the PSR J0435+3233 triple system.
The thin grey curve shows the combined flux-calibrated spectrum, and the
black curve is a smoothed representation for display.
Blue dashed lines identify prominent absorption features, including the
CH G band, Balmer lines, the Mg~b region, metal-line blends, Na~I~D,
and Ca~I. 
The Na~I~D feature may include an interstellar contribution.
Grey shaded intervals mark regions affected by telluric absorption or
night-sky features.
}
\label{fig:g14_spec}
\end{figure}

\begin{figure}
\centering
\includegraphics[width=0.5\linewidth]{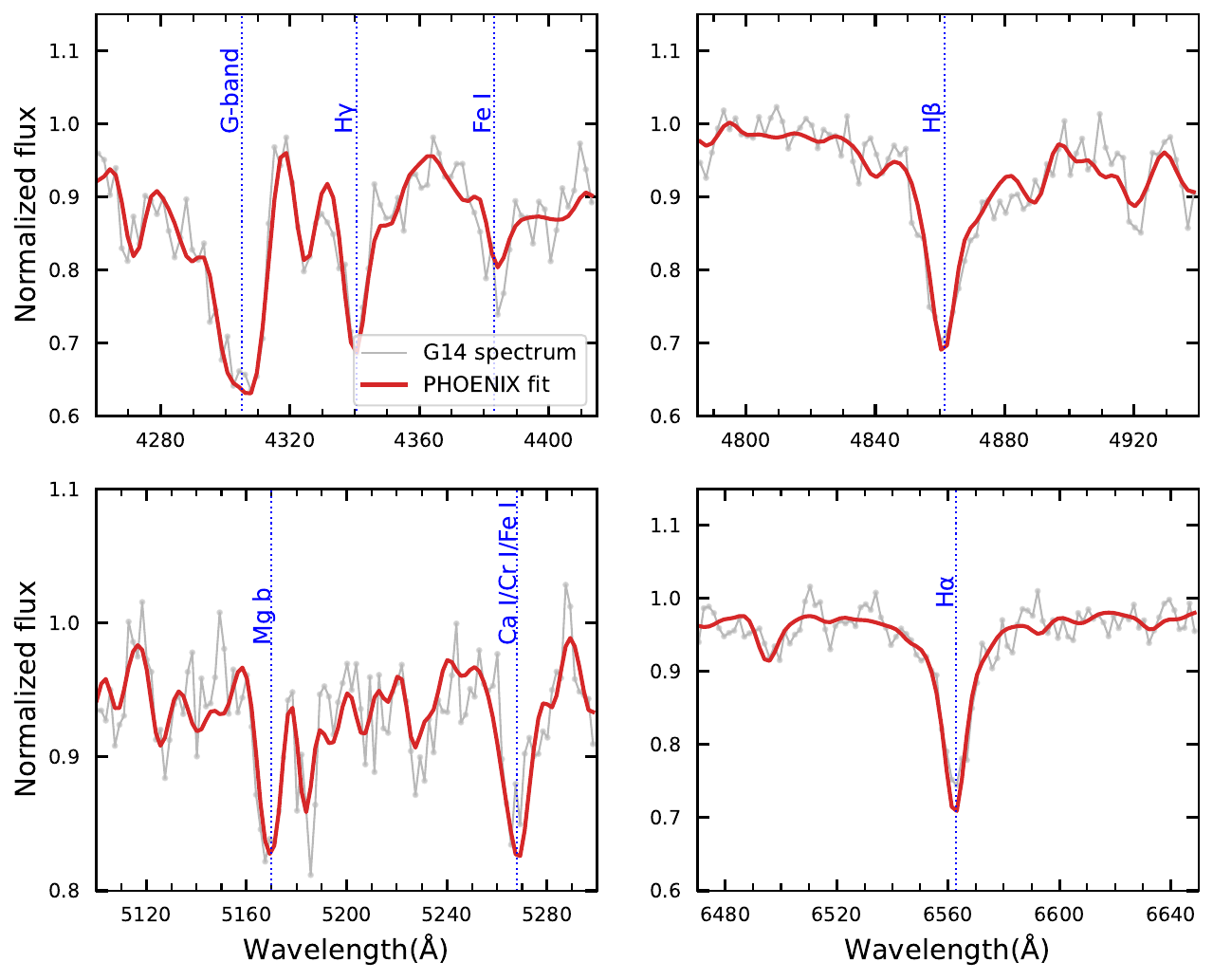}
\caption{
Local absorption-line fits to the combined G14 spectrum of the tertiary in the PSR J0435+3233 triple system. 
The panels show the CH G-band and H$\gamma$ region (upper left), H$\beta$ (upper right), the Mg~b and neighbouring metal-line region (lower left), and H$\alpha$ (lower right).
Grey points and connecting curves show the observed spectrum, and red curves show the best-fitting PHOENIX-ACES model spectrum.
The observed and synthetic spectra were normalized by their respective pseudo-continua.
Blue dotted lines mark the selected spectral features.
}
\label{fig:absline_fit}
\end{figure}

We obtained two low-resolution spectra with the G14 grism and a 1.8-arcsec slit with Lijiang $2.4$\,m \citep[see][]{2015RAA....15..918F,2019RAA....19..149W}. 
After bias subtraction, flat-fielding, wavelength calibration, and flux calibration, the spectra were aligned in wavelength and combined using inverse-variance weighting, as shown in Figure~\ref{fig:g14_spec}.

We fitted the local profiles of H$\gamma$, H$\beta$, H$\alpha$, and selected metal-line regions between 5000 and 5300~\AA\ by using PHOENIX-ACES atmosphere model spectra \citep[see][]{Husser2013A&A...553A...6H}.  
To account for the spectral resolution difference of the observed G14 spectrum and PHOENIX atmosphere model spectral, we resampled the high-resolution PHOENIX model onto the wavelength grid of the observed G14 spectrum.
We estimated and divided out the pseudo-continuum in both the observed and model spectra before fitting their absorption-line profiles.
The fitted parameters were $T_{\rm eff}$, $\log g$, and $[\mathrm{Fe/H}]$, together with a wavelength offset.
The wavelength offset was fitted to account for residual wavelength-calibration errors.
We adopted the Gaussian priors on $T_{\rm eff}$, $\log g$, and $[\mathrm{Fe/H}]=-0.10\pm0.20$ dex based on the SED posterior.
The line profile fitting results are shown in Figure~\ref{fig:absline_fit}.
The best-fitting local-profile model gives $T_{\rm eff}=6026\pm75$ K, $\log g=4.16\pm0.18$, and $[\mathrm{Fe/H}]=-0.11\pm0.12$ dex. 
The absorption-line profile fitting provides additional constraints on the atmospheric parameters beyond those from broadband SED fitting. 
Given the limited spectral resolution, the uncertainties in the atmospheric parameters may be larger than the reported statistical uncertainties.
The higher-resolution spectroscopy is needed to constrain the atmospheric parameters, particularly the metallicity, more precisely.

\subsection{Mass constraints}

For the optical counterpart identified as 171833395176138240 in Gaia DR3
\citep[see][]{Gaia2023}, \citet{BailerJones2021} gives a photogeometric distance $d=1.95^{+0.26}_{-0.23}\ \mathrm{kpc}$.
This estimate combines the Gaia parallax and photometric information with a Galactic prior, so it is not fully independent of the photometry used in our SED analysis.
Using the extinction-corrected Gaia $G$ magnitude, the photogeometric distance, and $BC_G\simeq 0.09$ mag from the best-fitting PHOENIX-ACES model, we estimate a luminosity of $L=1.97^{+0.66}_{-0.50}\,L_\odot$.
Combining the luminosity with the effective temperature gives a radius of $R=1.29^{+0.21}_{-0.18}\,R_\odot$. 
We then estimated the mass from this radius and the spectroscopic surface gravity, obtaining $M=0.87^{+0.55}_{-0.34}\,M_\odot$. 
The uncertainty reflects the errors in the Gaia distance and atmospheric parameters.
The estimate also assumes that the Gaia $G$-band flux is dominated by the tertiary rather than contaminated by the unresolved inner binary.
To further constrain its mass, we compare the effective temperature and luminosity derived here with stellar evolutionary tracks.

As a separate reference, we also estimate the mass from the empirical MS mass--luminosity relation (MLR) of \citet{Eker2018}, which was calibrated from stars in detached eclipsing binaries.
For $1.05<M/M_\odot\leq2.40$, their calibration is
\begin{equation}
\log_{10}(L/L_\odot)=4.329\,\log_{10}(M/M_\odot)+0.010.
\end{equation}
Inverting this relation for our luminosity gives $M_{\rm MLR}=1.16^{+0.08}_{-0.08}\,M_\odot$, including the luminosity uncertainty and the 0.14 dex scatter of the calibration. 
Because the tertiary is observed in a triple system, unresolved light from the inner binary can bias this mass if it contributes significantly to the Gaia $G$-band flux. 
The gravity-based mass range estimate is compatible with the tertiary masses in timing solutions of \citet{Yang2026}. 
We next examine the model-dependent mass and evolutionary state of the tertiary.

\begin{figure*}
\centering\includegraphics[width=.88\textwidth]{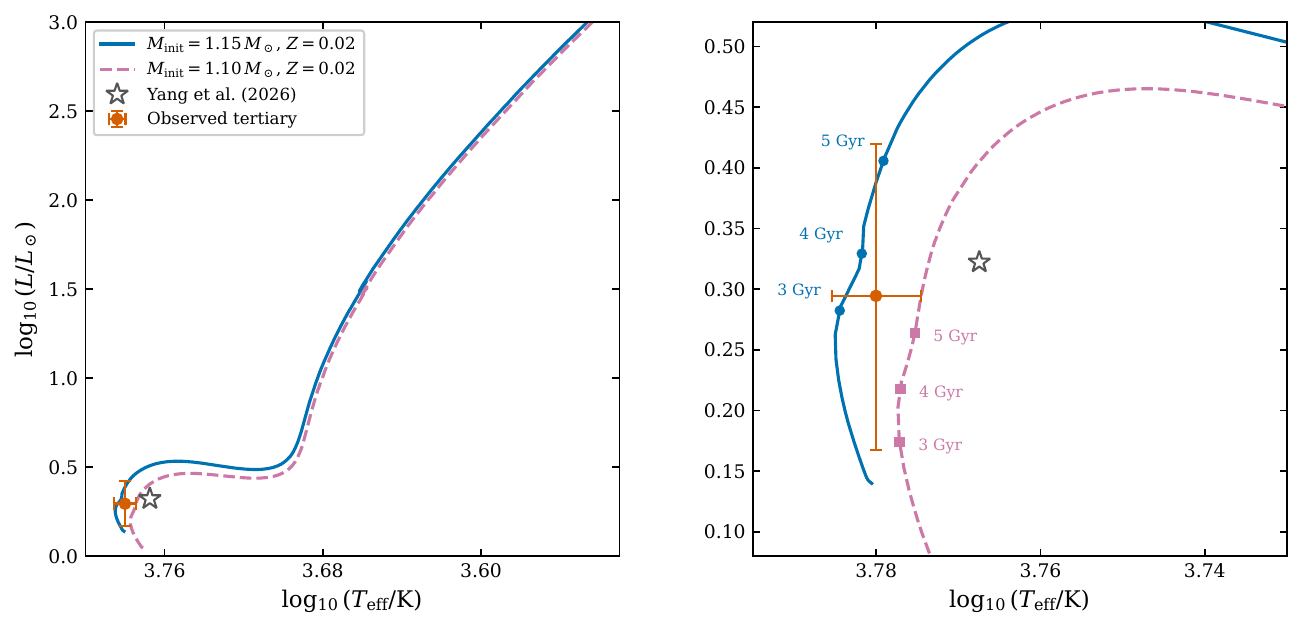}
\caption{
Hertzsprung--Russell diagram of the tertiary companion of
PSR J0435+3233.
The solid blue and dashed pink curves show the evolutionary
tracks of stars with initial masses of $1.15\,M_\odot$ and
$1.10\,M_\odot$, respectively, both at $Z=0.02$.
The left panel shows the evolution from the zero-age MS
to the red-giant branch, while the right panel enlarges
the region around the observational constraints.
The orange point represents our estimates of
$T_{\rm eff}=6026\pm75$ K and
$L=1.97^{+0.66}_{-0.50}\,L_\odot$.
The open star marks the archival estimate quoted by
\citet{Yang2026}, $T_{\rm eff}=5854$ K and $L=2.1\,L_\odot$.
Coloured markers in panel (b) indicate ages of 3, 4, and 5\,Gyr.
}\label{fig:tertiary_hr}
\end{figure*}

The tertiary is sufficiently distant from the inner binary
to avoid Roche-lobe overflow (RLOF) and significant binary
interactions during its evolution.
Figure~\ref{fig:tertiary_hr} presents the Hertzsprung--Russell diagram of the tertiary companion of
PSR J0435+3233.
The left panel in this figure shows the evolutionary tracks
from the zero-age MS to the red-giant phase,
while the right panel provides a closer view of the
observed region with age markers at 3, 4, and 5 Gyr.
The spectroscopic and photometric analyses presented above
give an effective temperature of
$T_{\rm eff}=6026\pm75\,{\rm K}$ and a luminosity of
$L=1.97^{+0.66}_{-0.50}\,L_\odot$. 
The tertiary is restricted to a
late main-sequence (MS) star, near the MS turnoff.
We compared the stellar evolutionary tracks with the
observed temperature and luminosity of the tertiary,
and found that its initial mass is likely in the range
of $\sim1.10-1.15\,M_\odot$.
Our results support Prof. J.~L. Han's argument for 
the second set of solutions
proposed by \citet{Yang2026}, i.e., 
$(M_{\rm NS},M_{\rm WD},M_3) = (1.34\pm0.15,\,0.305\pm0.023,\,1.13\pm0.07)\,M_\odot$.
Following helium core burning and envelope loss,
the tertiary is expected to finally form a
$\sim0.56\,M_\odot$ CO WD \citep[see also][]{Meng2008A&A...487..625M}.
If the system remains gravitationally bound and
dynamically stable during the subsequent mass loss,
the PSR J0435+3233 triple system may eventually evolve into a system consisting of an MSP and two WDs.

\section{Formation and evolution of the PSR J0435+3233 triple system} \label{sec:formation}

\subsection{A possible evolutionary scenario}

\begin{figure}
\centering
\includegraphics[width=0.5\linewidth]{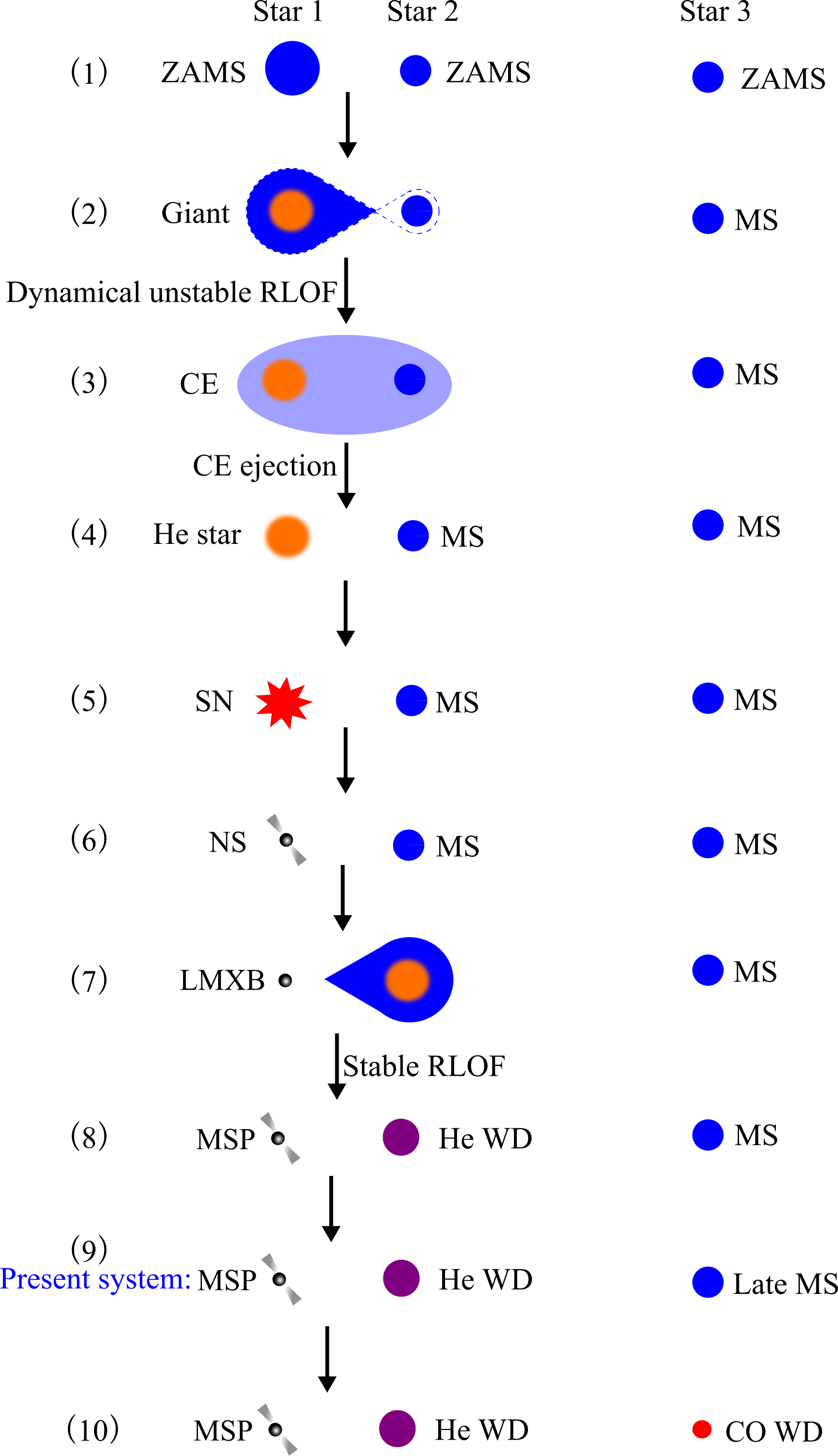}
\caption{A representative evolutionary pathway for the formation and
evolution of the PSR J0435+3233 triple system from the zero-age MS
(ZAMS) to its future evolutionary state.
The primordial hierarchical triple consists of a massive
primary and a lower-mass companion in the inner binary,
with a tertiary star in a wide outer orbit.
As the primary evolves, it undergoes RLOF
followed by CE evolution,
leaving a stripped He star.
The He star subsequently undergoes a SN
explosion and forms a NS.
After the supernova explosion, the inner companion eventually
fills its Roche lobe and transfers mass onto the surface of the NS,
recycling it into an MSP.
The mass donor then evolves into a He WD.
Meanwhile, the tertiary evolves independently and is
currently a late MS star.
In the future, the tertiary will evolve into a
CO WD, leaving a triple system consisting
of an MSP and two WDs if the system remains
gravitationally bound and dynamically stable.}
\label{fig:evolution}
\end{figure}

PSR J0435+3233 may originate from a primordial hierarchical triple system formed through the collapse of a common molecular cloud, consisting of a massive primary and a lower-mass companion in the inner binary, together with a distant tertiary star.
Figure~\ref{fig:evolution} shows a representative
evolutionary pathway for the formation of the PSR J0435+3233 triple system,
while Table~\ref{tab:stages} summarizes the corresponding system parameters at each stage.
The initial inner binary consists of two MS stars with masses of $12.0\,M_\odot$ and $2.3\,M_\odot$,
in a circular orbit with a period of $\sim749.6$\,d.
At an age of about $17.95$\,Myr, the inner primary expands
to fill its Roche lobe, initiating RLOF.
At this stage, the component masses are approximately
$11.81+2.30\,M_\odot$, with an inner orbital period
of $623.9$\,d.
The system subsequently enters a common-envelope (CE)
phase, during which orbital contraction helps eject
the envelope \citep[see][]{Ivanova2013A&ARv..21...59I}.
After CE ejection, the inner system consists of a
$2.75\,M_\odot$ He star and a $2.30\,M_\odot$ MS companion
in an orbit of $16$\,d.
Further expansion of the He star leads to another episode
of RLOF before NS formation.
At $\sim20.95$\,Myr,
the binary evolves into a system consisting of a $\sim1.20\,M_\odot$ NS
and a $\sim2.30\,M_\odot$ MS companion.

\begin{figure*}
\centering\includegraphics[width=.94\textwidth]{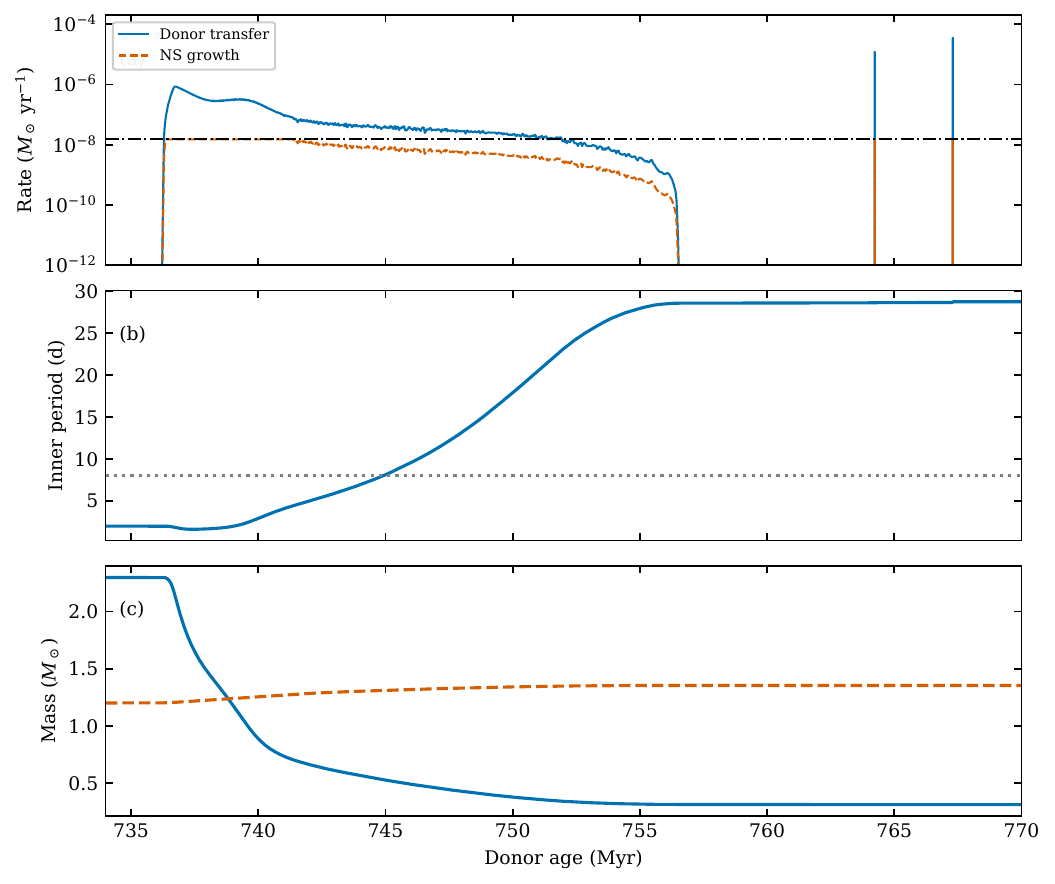}
\caption{Evolution of a representative inner binary model.
Panels (a), (b), and (c) show the mass-transfer and
NS accretion rates, the orbital period,
and the component masses as functions of the donor age,
respectively.
The age is measured from the beginning of the NS + MS
binary evolution, and the end of mass transfer corresponds
to Stage 8 in Table~\ref{tab:stages}.
The blue solid curves represent the mass-transfer
rate and mass, while the orange dashed curves indicate
the NS mass-growth rate and mass.
The black dash-dotted line in panel (a) marks the
adopted accretion-rate limit.
The calculated final orbital period is $28.75$\,d.
Additional angular momentum loss may help explain
the observed period of $8$\,d
(see Section~\ref{sec:discussion&summary} for further discussion).}
\label{fig:mesa}
\end{figure*}

We calculated a representative binary evolution
with an initial NS mass of $1.20\,M_\odot$ and an
MS donor of $2.30\,M_\odot$ using the stellar evolution code \textsc{MESA}
(version 10398; B.~Paxton et al.~
\citeyear{Paxton2011ApJS..192....3P},
\citeyear{Paxton2013ApJS..208....4P},
\citeyear{Paxton2015ApJS..220...15P},
\citeyear{Paxton2018ApJS..234...34P},
\citeyear{Paxton2019ApJS..243...10P}).
The initial inner orbital period is $2.00$\,d, and the adopted metallicity is $Z=0.02$.
Figure~\ref{fig:mesa} shows the evolution of the mass-transfer
rate, inner orbital period and component masses for the model
with an  accretion efficiency of 0.2.
The donor exhausts its central hydrogen before substantial
RLOF and already contains a helium core of
$\sim0.20\,M_\odot$ when the mass-transfer process begins.
The mass-transfer phase lasts for $\sim20.17$ Myr, with an peak mass-transfer rate of $8.52\times10^{-7}\,M_\odot\,{\rm yr}^{-1}$.
The inner orbital period first decreases to $\sim1.61$\,d
and subsequently increases as the donor is stripped.
Two brief episodes of renewed RLOF occur at $\sim764.23$ and $\sim767.30$\,Myr,
associated with hydrogen-shell flashes above the helium core \citep[see][]{Istrate2016A&A...595A..35I}.
The remnant subsequently contracts towards the WD cooling sequence and eventually forms a He WD with a mass of $0.31\,M_\odot$.
In addition,
the NS could reach a final mass of $1.35\,M_\odot$
by assuming an accretion efficiency of $0.2$,
consistent with the second solution reported by \citet{Yang2026}.
The accreted mass of $0.15\,M_\odot$
is sufficient to spin up the NS to
millisecond periods \citep[see][]{Tauris2012MNRAS.425.1601T}.
For more studies on the formation of MSPs, see, e.g., 
\citet{Tauris1999A&A...350..928T},
\citet{Podsiadlowski2002ApJ...565.1107P},
\citet{LvGuoliang2017ApJ...847...62L},
\citet{Chen2020ApJ...900L...8C},
\citet{Wang2022MNRAS.510.6011W},
\citet{LiuD.2023MNRAS.521.6053L},
\citet{Wang2024MNRAS.532.2196W},
\citet{GuoYunlang2025ApJ...992..144G} and
\citet{Wang2026RAA....26k2001W}, etc.

\begin{table*}
\centering\scriptsize
\caption{Triple system parameters at different stages
of the proposed evolutionary scenario for PSR J0435+3233
(Figure~\ref{fig:evolution}).}
\label{tab:stages}

\begin{tabular*}{\textwidth}{@{\extracolsep{\fill}}lccccc}
\hline\hline
Stage number & 1 & 2 & 3 & 4 & 5\\
\hline
Evolutionary stage & Primordial & Giant RLOF & Common envelope & Stripped He star & Supernova\\
Inner primary & ZAMS & Giant & Core + envelope & He star & Exploding star\\
Inner secondary & ZAMS & MS & Embedded MS & MS & MS\\
Tertiary & ZAMS & MS & MS & MS & MS\\
$M_1$ ($M_\odot$) & $12.00$ & $11.81$ & $11.81$ & $2.75$ & $\sim2.75$\\
$M_2$ ($M_\odot$) & $2.30$ & $2.30$ & $2.30$ & $2.30$ & $\sim2.30$\\
$M_3$ ($M_\odot$) & $\sim1.15$ & $\sim1.15$ & $\sim1.15$ & $\sim1.15$ & $\sim1.15$\\
$P_{\rm in}$ (d) & $749.59$ & $623.92$ & $623.92$ & $15.92$ & $15.92$\\
$P_{\rm out}$ (yr) & $20.00$ & $20.00$ & $20.00$ & $20.00$ & $20.00$\\
$e_{\rm out}$ & $0.00$ & $0.00$ & $0.00$ & $0.00$ & $0.00$\\
Age (Myr) & $0.00$ & $\sim17.95$ & $\sim17.95$ & $\sim17.95$ & $\sim20.95$\\
\hline
\end{tabular*}

\par\medskip

\begin{tabular*}{\textwidth}{@{\extracolsep{\fill}}lccccc}
\hline
Stage number & 6 & 7 & 8 & 9 & 10\\
\hline
Evolutionary stage & NS + MS & Mass transfer & Recycled binary & {\bf Present system} & Possible future\\
Inner primary & NS & Accreting NS & MSP & MSP & MSP\\
Inner secondary & MS & Post-MS donor & He WD & He WD & He WD\\
Tertiary & MS & MS & MS & Late MS & CO WD\\
$M_1$ ($M_\odot$) & $1.20$ & $1.20$ & $1.35$ & $1.35$ & $1.35$\\
$M_2$ ($M_\odot$) & $2.30$ & $2.30$ & $0.31$ & $0.31$ & $0.31$\\
$M_3$ ($M_\odot$) & $\sim1.15$ & $\sim1.15$ & $\sim1.15$ & $\sim1.15$ & $\sim0.56$\\
$P_{\rm in}$ (d)  & $1.41$ & $2.00$ & $28.75^{\mathrm{a}}$ & $8.00$ & $8.00$\\
$P_{\rm out}$ (yr) & $\sim73.50$ & $\sim73.50$ & $\sim73.50$ & $\sim73.50$ & $\sim80.00$\\
$e_{\rm out}$ & $\sim0.60$ & $\sim0.60$ & $\sim0.60$ & $\sim0.60$ & $\sim0.60$\\
Age (Myr)     & $\sim20.95$ & $\sim757.21$ & $\sim788.25$ & $\sim4500.00$ & $\sim7500.00$\\
\hline
\end{tabular*}

\par\medskip
\parbox{\textwidth}{
\footnotesize
\textit{Notes.}
$M_1$, $M_2$ and $M_3$ denote the masses of the
inner primary, inner secondary and tertiary,
respectively.
$P_{\rm in}$ and $P_{\rm out}$ are the inner and outer
orbital periods, and $e_{\rm out}$ is
the outer orbital eccentricity.

\textsuperscript{a}
The calculated final inner orbital period of $28.75$\,d
is longer than the observed value of approximately $8.0$\,d.
Additional angular momentum loss during the mass-transfer process
may help to explain this discrepancy. For more discussions, see Section 4.
}
\end{table*}

\subsection{Survival of the triple system}\label{sec:survival}
The instantaneous mass loss and natal kick associated with the
formation of a NS star can alter both the orbit and the
centre-of-mass motion of the inner binary \citep[see, e.g.,][]{Smartt2009ARA&A,
Podsiadlowski2004ApJ...612.1044P,Wang2026RAA....26c2001W}, thereby affecting
whether the tertiary remains gravitationally bound.
To investigate the survival of the triple system,
we calculated the fraction of systems satisfying the
post-supernova orbital constraints as a function of the
natal kick velocity and the pre-supernova outer orbital period.


We adopted pre-supernova inner-binary masses of
$2.0+2.0\,M_\odot$, an inner orbital period of $2\,{\rm d}$,
and a tertiary mass of $1.0\,M_\odot$.
Both the inner and outer orbits were initially assumed
to be circular and coplanar.
The exploding star was assumed to form a
$1.2\,M_\odot$ NS star, corresponding to an
instantaneous mass loss of $0.8\,M_\odot$.
For each set of parameters, the natal kick magnitude was fixed,
while its direction was sampled isotropically
and the orbital phases of the inner and outer binaries were sampled independently from uniform distributions.
We first updated the velocity of the exploding star
and calculated the resulting centre-of-mass recoil
of the inner binary.
The inner binary was then approximated as a point mass
to determine the response of the outer orbit to the
mass loss and centre-of-mass recoil
\citep[see][]{Pijloo2012MNRAS.424.2914P}.

We required both the inner and outer orbits to remain
gravitationally bound after the supernova.
Meanwhile,
the post-supernova outer orbital period and eccentricity
were further constrained to
$60 \leq P_{\rm out,post}/{\rm yr} \leq 80$
and $0.5 \leq e_{\rm out,post} \leq 0.7$.
The probability of satisfying these conditions
is calculated as $\widehat{p}=N_{\rm hit}/N_{\rm all}$,
where $N_{\rm hit}$ and $N_{\rm all}$ represent the numbers
of successful and total realizations, respectively.
We performed $10^5$ Monte Carlo realizations for each
parameter combination.

\begin{figure*}
\centering\includegraphics[width=0.6\textwidth]{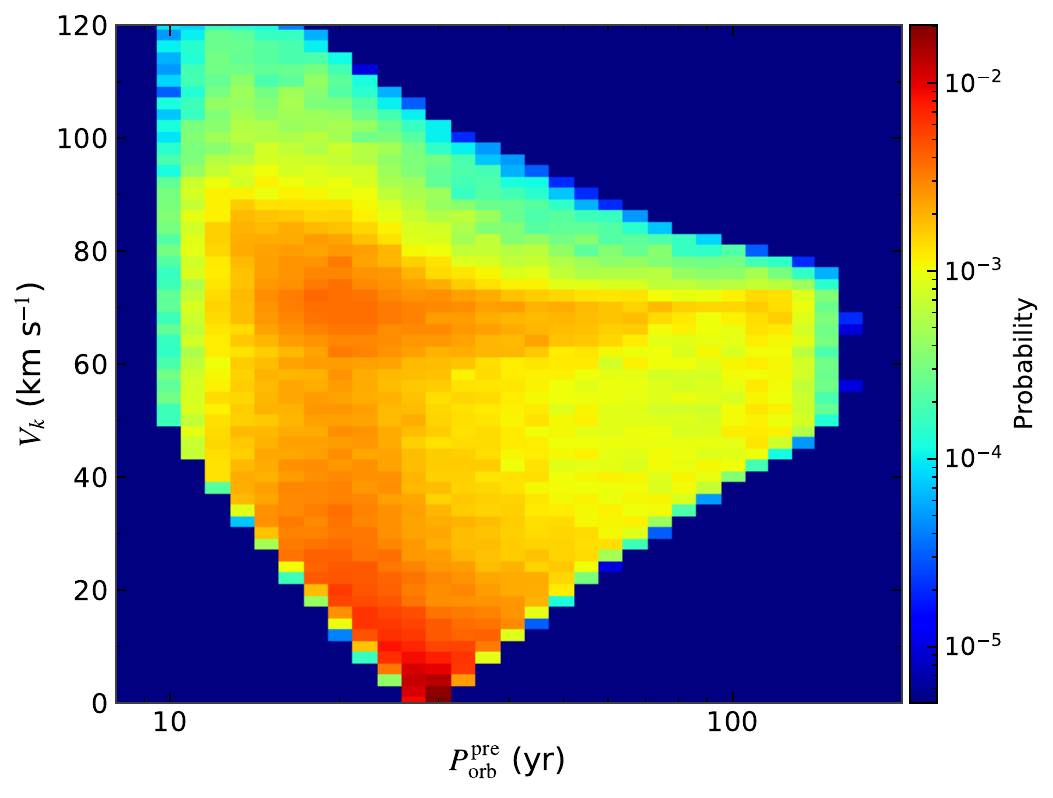}
\caption{
Probability of the triple system surviving the supernova
explosion and satisfying the post-supernova orbital constraints
as a function of the pre-supernova outer orbital period
and natal kick velocity.
The calculations cover initial outer orbital periods of
$2$--$200\,{\rm yr}$ and natal kick velocities of
$0$--$120\,{\rm km\,s^{-1}}$.
Both the inner and outer orbits are initially assumed
to be circular and coplanar.
For each parameter combination, $10^5$ Monte Carlo
realizations are performed with random kick directions
and orbital phases.
We require that the triple system remains gravitationally
bound after the supernova, with the post-supernova outer
orbital period and eccentricity within $60$--$80\,{\rm yr}$
and $0.5$--$0.7$, respectively.
The colour scale indicates the probability on a
logarithmic scale.
}
\label{fig:survival}
\end{figure*}

Figure~\ref{fig:survival} shows the fraction of systems
satisfying the post-supernova orbital constraints as a
function of the pre-supernova outer orbital period
and natal kick velocity.
The calculations cover outer orbital periods of
$2$--$200\,{\rm yr}$ and kick velocities of
$0$--$120\,{\rm km\,s^{-1}}$.
The probability is generally higher at
relatively low kick velocities and pre-supernova
outer orbital periods of a few tens of years.
Even without a natal kick, symmetric supernova mass loss
can induce a recoil of the inner-binary centre of mass
through the Blaauw mechanism, thereby increasing the
outer orbital eccentricity.
As the natal kick velocity increases, the survival
of the triple system becomes more dependent on
favourable kick directions and orbital phases.
Nevertheless, systems satisfying the orbital constraints
can still be found for kick velocities up to
approximately $100\,{\rm km\,s^{-1}}$.
This suggests that the formation of PSR J0435+3233
does not necessarily require an exceptionally weak
natal kick.

\section{Discussion and Summary} \label{sec:discussion&summary}

Our Lijiang $2.4$\,m photometry and spectroscopy provide additional constraints on the atmospheric and fundamental properties of the tertiary in the PSR J0435+3233 triple system. 
The broadband SED and absorption-line fits indicate an effective temperature of approximately 6000\,K, while the inferred luminosity and surface gravity allow estimates of its radius and mass.
We limit the tertiary as a late MS star and its mass in the range of $\sim1.10-1.15\,M_\odot$, 
supporting the second solution proposed by \citet{Yang2026}.
These estimates, however, remain subject to observational and modelling uncertainties. 
The limited spectral resolution blends neighbouring absorption features and weakens the constraints on surface gravity and metallicity.
The line-profile results also depend on the adopted atmosphere models, parameter priors, continuum normalization, and instrumental line-spread function. 
The quoted formal fitting errors therefore do not represent the full uncertainty budget.
Our results should thus be regarded as preliminary constraints on the tertiary properties. 
Future higher-resolution spectroscopy and tighter distance constraints are needed to determine its mass, composition, and evolutionary state more securely.

Although our representative model produces the expected
NS and He WD masses, the final inner orbital period
of $28.75\,{\rm d}$ is substantially longer than the
observed value of approximately $8.0\,{\rm d}$.
During the mass-transfer process, the orbital evolution depends
on the amount of mass lost from the system and
the specific angular momentum carried away by
the ejected material.
The discrepancy may therefore indicate that
the angular momentum loss adopted in our model
is insufficient to reproduce the observed orbital period.
Previous studies have shown that mass outflows through
the outer Lagrangian point $L_2$ can efficiently remove
orbital angular momentum and produce more compact
binary systems \citep[see, e.g.,][]{Shao2012ApJ...745..165S,Picco2024A&A...681A..31P,Zhao2026}.
Such a mechanism may help reduce the final orbital period
of PSR J0435+3233, although further calculations are
needed to determine whether the observed period can
be reproduced while maintaining agreement with
the component masses.

Our evolutionary model produces NS and He WD masses
consistent with the second solution of \citet{Yang2026},
which corresponds to a mutual inclination of approximately
$54^\circ$ between the inner and outer orbits.
This inclination may be produced by the natal kick
associated with the supernova explosion.
For a triple system with a large mutual inclination,
long-term gravitational perturbations from the tertiary
may induce von Zeipel--Lidov--Kozai (ZLK) oscillations,
affecting the inner orbital eccentricity and subsequent
mass-transfer process.
However, these oscillations may be suppressed by
relativistic and tidal precession \citep[see][]{Naoz2016ARA&A..54..441N}.
In addition, mass loss through stellar winds,
CE ejection, and non-conservative mass
transfer may alter the outer orbital period and
eccentricity, while the expansion of the inner orbit
during the later mass-transfer phase may affect
the dynamical stability of the triple system
\citep[see, e.g.,][]{Mardling2001MNRAS.321..398M, Toonen2016ComAC...3....6T}.
In this article, we mainly investigate the survival of
the triple system after the supernova and whether
the resulting outer orbital period and eccentricity
are consistent with observations.
The outer orbital parameters in Table~2 are therefore
illustrative and do not represent a fully self-consistent
three-body evolution calculation.
Further studies are needed to investigate these
dynamical effects on the formation of the PSR J0435+3233 triple system.

MSPs residing in gravitationally bound triple systems are exceptionally scarce.‌ 
PSR J0435+3233 is the second MSP discovered in a triple system 
that is currently in a rare evolutionary state.
In this article, we presented the observational constraints on the PSR J0435+3233 
triple system, supporting the second solution of \citet{Yang2026}.
We also discussed the formation and evolution of this triple system, together with its survival probability. 
A possible origin of PSR J0435+3233 involves envelope stripping of a massive inner primary, formation of a NS while retaining a tertiary, and later mass transfer from the inner secondary. 
Our model with an accretion efficiency of $0.2$ produces a $1.35\,M_\odot$ NS and a $0.31\,M_\odot$ He WD.
This triple system are expected to evolve into an MSP and two WDs finally.
In the light of the importance of MSP triple systems, 
larger samples and more theoretical modelling are expected.

\section*{Acknowledgements}

We acknowledge the support of the staff of the Lijiang 2.4\,m telescope. 
This telescope is supported by the Chinese Academy of Sciences (CAS) and the People's Government of Yunnan Province, and operated and managed by Yunnan Observatories, CAS.

The authors are supported by the National Natural Science Foundation of China 
(Nos 12225304, 12288102, 12673087, 12588202, 12273105 and 12403035), 
the CAS Project for Young Scientists in Basic Research (YSBR-148), the Yunnan Revitalization Talent Support Program (Yunling Scholar Project), the Yunnan Science and Technology Program (Nos 202501AS070005, 202605AS350010, 202601BC070011 and 202401AV070006), and the International Centre of Supernovae (ICESUN), Yunnan Key Laboratory of Supernova Research (No. 202505AV340004).


\bibliographystyle{astronomycomm}
\makeatletter
\def \@biblabel#1{}
\bibliography{acsample}




\end{document}